\documentclass[a4paper,fleqn]{cas-dc}
\usepackage{amssymb}
\usepackage{amsmath}
\usepackage{tikz}
\usetikzlibrary{shapes,arrows}
\usetikzlibrary{arrows.meta, decorations.markings}
\usepackage{amsthm}
\usepackage{subcaption}
\usepackage{flushend}

\newtheorem{remark}{Remark}
 
\newtheorem{defn}{Definition}
\newtheorem{theorem}{Theorem}
\newtheorem{corollary}[theorem]{Corollary}
\newtheorem{lem}{Lemma}

\usepackage[numbers]{natbib}

\def\tsc#1{\csdef{#1}{\textsc{\lowercase{#1}}\xspace}}
\tsc{WGM}
\tsc{QE}

\begin{document}
\let\WriteBookmarks\relax
\def\floatpagepagefraction{1}
\def\textpagefraction{.001}

\shorttitle{}    

\shortauthors{Raghvendra Kaushik and Arnab Dey}  

\title [mode = title]{Vehicle Platoon Control with Obstacle Avoidance and Practical String Stability}
\tnotemark[1]

\tnotetext[1]{This work was supported by Anusandhan National Research Foundation
	(ANRF), GoI, under the grant CRG/2022/006114.}

\author[1]{Raghvendra Kaushik}
\ead{r_kaushik@ee.iitr.ac.in}

\affiliation[1]{organization={Department of Electrical Engineering},
            addressline={Indian Institute of Technology Roorkee}, 
            city={Roorkee},
            postcode={247667}, 
            state={Uttarakhand},
            country={India}}

\author[1]{Arnab Dey}[orcid=
0000-0003-2621-1490]
\cormark[1]
\ead{arnab.dey@ee.iitr.ac.in}

\cortext[cor1]{Corresponding author}

\begin{abstract}
This paper addresses trajectory tracking, formation regulation, and cruising velocity consensus for vehicle platoons navigating around fixed obstacles under bounded disturbances. Ensuring safe obstacle avoidance while maintaining bounded tracking errors, regardless of the platoon size, remains challenging. Artificial potential fields (APFs) provide a computationally simple obstacle avoidance mechanism, but their unbounded repulsive forces complicate robustness analysis and can prevent exact formation recovery during obstacle interaction. To address these issues, a distributed controller is developed by combining APFs with negative-imaginary dissipativity. Input-output linearization of the vehicle kinematics yields output strictly negative imaginary dynamics, and the attractive and repulsive potentials are incorporated into a composite storage function, thereby providing a unified dissipativity framework for platoon formation and obstacle avoidance. Under a safe initial configuration, the proposed controller guarantees that all vehicles maintain a safe distance from the obstacles during the course of platooning. To address scalability, a periodic reference-pinning architecture is considered to obtain an explicit lower bound on the smallest eigenvalue of the augmented Laplacian independent of platoon length. Together with a separate uniform bound on the aggregate repulsive input, this spectral certificate establishes practical input-to-state string stability for the platoon under bounded external disturbances. In the absence of obstacles, standard input-to-state string stability is recovered, with formation error converging exponentially to zero in the disturbance-free case. A numerical example illustrates obstacle avoidance, disturbance rejection, and formation recovery.
\end{abstract}





\maketitle

\section{Introduction}\label{sec1}
The rapid growth in the number of vehicles worldwide has intensified challenges related to traffic congestion, road safety, energy consumption, and environmental pollution. Autonomous driving and vehicle platooning have emerged as promising technologies to address these challenges by improving traffic throughput, reducing fuel consumption, and enhancing transportation safety through cooperative vehicle coordination \cite{montanaro2019towards,eskandarian2012handbook,jia2015survey,fakhfakh2020vehicle}.
Reliable platoon operation also requires robustness to disturbances and the ability to negotiate environmental obstacles. These requirements become particularly challenging as the platoon grows, since the stability of a platoon with a fixed number of vehicles does not guarantee that tracking errors remain uniformly bounded independently of the platoon size.
Consequently, distributed coordination, obstacle avoidance, and string stability are closely related objectives in the design of autonomous vehicle platoons \cite{jia2015survey,feng2019string}.

Various control approaches have been developed for platoon coordination and disturbance rejection. Integral sliding-mode control has been used to regulate constant inter-vehicular spacing \cite{li2018integral}, while adaptive and robust control methods address uncertain vehicle dynamics and interactions \cite{gao2018distributed,gao2016robust}. Consensus-based approaches exploit information exchanged between neighbouring vehicles to achieve cooperative motion \cite{zheng2019cooperative,yang2019consensus}. In addition to maintaining a stable platoon formation, another fundamental performance requirement for vehicle platoons is \emph{string stability}, which ensures that disturbances acting on one vehicle do not amplify as they propagate downstream through the platoon. String stability plays a crucial role in preventing oscillatory traffic behavior, improving passenger comfort, and maintaining safe inter-vehicular distances \cite{swaroop2002string,seiler2004disturbance}. Among various formulations, input-to-state string stability (ISSS) provides an effective framework for characterizing the propagation of bounded external disturbances through interconnected vehicle platoons and for quantifying their influence on the platoon states \cite{feng2019string}.
However, while these string-stability-based approaches address disturbance attenuation and platoon formation, obstacle avoidance is generally not considered a primary performance objective.
Incorporating obstacle avoidance into such an analysis requires accounting for the additional, state-dependent inputs generated during avoidance manoeuvres.

Artificial potential fields (APFs) offer a computationally simple mechanism for combining formation regulation and obstacle avoidance. Attractive potentials guide vehicles towards their desired positions, while repulsive potentials generate avoidance actions near obstacles \cite{Khatib1985,ge2002dynamic}. APF-based methods have also been applied to cooperative vehicle motion and overtaking \cite{xie2022distributed}. However, their integration with platoon control is not straightforward due to its nonlinear nature and possible unbounded obstacle potentials near the prescribed safety boundary.
A rigorous analysis must therefore distinguish obstacle safety from formation recovery and identify the additional conditions under which disturbance-response bounds remain uniform in platoon length.

Negative-imaginary (NI) dissipativity provides a natural connection between vehicle dynamics and the gradient structure of APF control. Its supply rate \(u^\top\dot y\), where $u$ and $y$ are the input and output of the system, respectively, allows potential-gradient feedback terms to be combined directly with the derivative of a plant storage function.
NI systems theory has emerged as an effective framework for analyzing the stability of interconnected dynamical systems due to its favorable robustness properties and well-established stability results for positive-feedback interconnections \cite{4522621,lanzon2017feedback,dey2016absolute,behera2022control,mabrok2014generalizing,ferrante2017discrete,lanzon_parijat_tac2022_ioni,dey2019integral}. Recent studies have employed NI systems theory to address cooperative control problems such as output consensus in multi-agent systems \cite{7027157,wang2015robust,shi2022output,kaushik2024output} and formation control of train and aircraft platoons \cite{li2021robust,su2024negative}. Furthermore, \cite{11625552} developed a systematic control framework for vehicle platoons to achieve trajectory tracking, uniform longitudinal inter-vehicular spacing, and longitudinal velocity consensus. However, the framework in \cite{11625552} is limited to the longitudinal dynamics of vehicles and does not account for the lateral vehicle dynamics that are essential for lane-keeping and obstacle avoidance in realistic driving scenarios. Moreover, the aforementioned works primarily focus on consensus and formation objectives without incorporating APF-based obstacle avoidance or providing rigorous theoretical guarantees of string stability for vehicle platoons. 
In order to establish string stability of the connected vehicle fleet, pinning at least one vehicle to the reference makes the augmented Laplacian positive definite. This guarantees the stability of the nominal formation-error dynamics for each fixed platoon but does not ensure a positive lower bound on the minimum eigenvalue of the augmented Laplacian that is independent of the platoon length.
The associated decay rate and disturbance-gain estimate can therefore deteriorate as vehicles are added. To address this scalability issue, this paper considers periodic reference pinning, with a fixed number of communication edges between consecutive pinned vehicles, and derives an explicit spectral certificate valid for all platoon lengths.

Motivated by the above observations, this paper develops a dissipativity-based APF distributed control framework for vehicle platooning with obstacle avoidance and input-to-state string stability. The proposed controller enables the platoon to track a prescribed trajectory, maintain the desired inter-vehicular spacing, and achieve cruising velocity consensus while safely navigating around fixed obstacles.
The contributions of this paper are threefold. First, the input–output linearized connected vehicles model is shown to possess the output strictly negative imaginary (OSNI) property, and a distributed controller is constructed by combining the OSNI dynamics with attractive and repulsive APF feedback within a common dissipativity framework.
Under suitable assumptions on the initial safety margin, the proposed framework guarantees safe navigation for all vehicles in the platoon. 
Second, to obtain a stability bound that is independent of the platoon length, a uniform lower bound on the eigenvalue of the augmented Laplacian is derived for the periodically pinned communication topology. Third, this spectral certificate is utilized to establish practical ISSS under a uniform bound on the aggregate repulsive input. In the absence of obstacles, the result reduces to the standard ISSS; when disturbances also vanish, the formation error converges exponentially to zero, yielding reference tracking, the desired relative positions, and velocity agreement in the controlled outputs.


\textit{Notation:} Let \(\mathbb{R}^{m\times n}\) denote the set of all real matrices with \(m\) rows and \(n\) columns. The identity matrix of dimension $n \times n$ is represented by $I_n$,  and $\mathbf{1}_n$ is the $n\times 1$ vector where all entries are $ 1 $. The symbols $P^\top$ and $P^*$ refer to the transpose and conjugate transpose of the matrix $P$, respectively. \(\ker(P)\) denotes the null space of the matrix \(P\), while \(\lambda_{\min}(P)\) and \(\lambda_{\max}(P)\) represent the minimum and maximum eigenvalue of \(P\), respectively. The notation \(\Vert \cdot \Vert\) is used for the Euclidean norm of a vector. The notation \(A \otimes B\) represents the Kronecker product of the matrices \(A\) and \(B\).

\section{Technical Preliminaries}
This section recalls the nonlinear NI and OSNI inequalities and the graph notation used below.

\subsection{Negative-imaginary systems}
We consider the nonlinear system given by
\begin{equation}
	\begin{aligned}
		\dot{x}(t)&=f(x(t),u(t)),\\
		y(t)&=h(x(t)),
	\end{aligned}
	\label{gnl systm}
\end{equation}
where \(f: \mathbb{R}^q \times \mathbb{R}^m \to \mathbb{R}^q\) is Lipschitz, while \(h: \mathbb{R}^q \to \mathbb{R}^m\) is assumed to be continuously differentiable.

\begin{defn}[\cite{shi2022output}]
	The system \eqref{gnl systm} is said to have NI dynamics if there exists a continuously differentiable storage function \(V: \mathbb{R}^q \rightarrow \mathbb{R}\) that is positive semidefinite and satisfies
	\begin{align}
		\dot{V}(x(t))\leq u(t)^\top\dot{y}(t),~~~~\text{$\forall t\geq0$}.
		\label{NI eqn}
	\end{align}
\end{defn}

\begin{defn}[\cite{shi2022output}]\label{OSNI}
	The system \eqref{gnl systm} is called an OSNI if there exist a continuously differentiable positive semidefinite storage function \(V: \mathbb{R}^q \rightarrow \mathbb{R}\) and a constant $\delta>0$ such that
	\begin{align}
		\dot{V}(x(t))\leq u(t)^\top\dot{y}(t)-\delta \Vert \dot{y}(t)\Vert^2,~~~~\text{$\forall t\geq0$}.
		\label{ISNI eqn}
	\end{align}
\end{defn}
The associated $\delta$ is referred to as the output strictness constant.


\subsection{Graph theory preliminaries}
A graph \(\mathcal{G} = (\mathcal{V}, \mathcal{E})\) consists of a nonempty set of nodes \(\mathcal{V} = \{v_1, \dots, v_n\}\) and a set of ordered pairs \(\mathcal{E} \subseteq \mathcal{V} \times \mathcal{V}\), referred to as edges, indicating the communication connections among the nodes. Let \(A = [a_{ij}] \in \mathbb{R}^{n \times n}\) denote the adjacency matrix of a graph, where each diagonal entry satisfies \(a_{ii} = 0\). For \(i \neq j\), 
\[
a_{ij} =
\begin{cases}
	1, & \text{if } (v_i, v_j) \in \mathcal{E}, \\
	0, & \text{otherwise}.
\end{cases}
\]
In the present study, we consider a connected undirected graph $\mathcal{G}$ representing bidirectional communication among the vehicles. In an undirected graph, \(a_{ji} = a_{ij}\). For each node \(i\), its degree is computed as \(d_i = \sum_j a_{ij}\), and the degree matrix \(D \in \mathbb{R}^{n \times n}\) is formed as \(D = \mathrm{diag}(d_1, d_2, \dots, d_n)\). The Laplacian matrix $L_n$ is defined as $L_n=D-A$. For an undirected connected graph, the Laplacian matrix \(L_n\) possesses a single zero eigenvalue associated with the eigenvector \(\mathbf{1}_n\), while all remaining eigenvalues are real and strictly positive. Consequently, $\ker(L_n) = \mathrm{span}\{\mathbf{1}_n\}$.

\subsection{Modelling of unicycle-type vehicles}
The unicycle-type vehicle model is considered in this work as it captures the fundamental kinematic and nonholonomic constraints of ground vehicles while preserving analytical tractability. The use of such a framework for problems involving multiple vehicles is also standard (see \cite{bayuwindra2016combined,6019059,tao2023lyapunov}).

Consider a set of \( n \geq 2 \) unicycle-type vehicles, and the kinematic equations for the \( i \)-th vehicle are given by:
\begin{equation}
	\begin{aligned}
		\dot{x}_i&=u_{i1}\cos(\phi_i),\\
		\dot{y}_i&=u_{i1}\sin(\phi_i),\\
		\dot{\phi}_i&=u_{i2},\qquad\qquad\forall i\in\{1,\cdots,n\},
	\end{aligned}
	\label{wmr kinematics 2}
\end{equation}
where \(\begin{bmatrix} x_i , y_i \end{bmatrix}^\top \in \mathbb{R}^2\) specifies the position, while \(\phi_i \in \mathbb{R}\) denotes the orientation of the \(i\)-th vehicle. Let the input vector 
\( U_i = \begin{bmatrix} u_{i1} , u_{i2} \end{bmatrix}^\top \in \mathbb{R}^2 \), be applied to the \( i \)-th vehicle. The output vector of the \( i \)-th vehicle is considered as 
\( Y_i = \begin{bmatrix} x_i , y_i \end{bmatrix}^\top \in \mathbb{R}^2 \).

\section{Vehicle Kinematics from Negative Imaginary Perspective}
We consider vehicles whose kinematics are governed by \eqref{wmr kinematics 2}. In this section, we demonstrate that there exists a nonlinear control law for each nonholonomic vehicle that results in satisfying the OSNI property of the closed-loop.

We employ input–output linearization and introduce two new output variables to be controlled as follows:
\begin{equation}
	\begin{aligned}
		\widetilde{x}_i&=x_i+l\cos{\phi_i},\\
		\widetilde{y}_i&=y_i+l\sin{\phi_i},
	\end{aligned}
	\label{new output wmr}
\end{equation}
where \( l > 0 \) denotes the distance between \((\widetilde{x}_i, \widetilde{y}_i)\) and \((x_i, y_i)\). Based on the kinematic model in \eqref{wmr kinematics 2}, the dynamic equations of the \(i\)-th vehicle can be expressed as follows:
\begin{equation}
	\begin{aligned}
		{H}_i:\quad\begin{bmatrix}
			\dot{\widetilde{x}}_i\\\dot{\widetilde{y}}_i
		\end{bmatrix}&=F(\phi_i)\begin{bmatrix}
			u_{i1}\\u_{i2}
		\end{bmatrix},\\
		\widetilde{Y}_i&=\begin{bmatrix}
			\widetilde{x}_i,\widetilde{y}_i
		\end{bmatrix}^\top,
	\end{aligned}
	\label{new kinematics wmr}
\end{equation}
where $F(\phi_i)=\begin{bmatrix}
	\cos{\phi_i}&-l\sin{\phi_i}\\\sin{\phi_i}&l\cos{\phi_i}
\end{bmatrix}$. Since $\det F(\phi_i)=l>0$, the inverse exists for every heading, and the input transformation is
\begin{align}
	\begin{bmatrix}
		u_{i1}\\
		u_{i2}
	\end{bmatrix}=F(\phi_i)^{-1}\begin{bmatrix}
		w_{i1}\\
		w_{i2}
	\end{bmatrix},
	\label{control law}
\end{align}
where $W_i=\begin{bmatrix}
	w_{i1},w_{i2}
\end{bmatrix}^\top\in\mathbb{R}^2$ is the new input to the system. The resulting system, therefore, becomes
\begin{equation}
	\begin{aligned}
		\widehat{H}_i:~~~\dot{\widetilde{x}}_i&=w_{i1},\\
		\dot{\widetilde{y}}_i&=w_{i2},\\
		\widetilde{Y}_i&=\begin{bmatrix}
			\widetilde{x}_i, \widetilde{y}_i
		\end{bmatrix}^\top.
	\end{aligned}
	\label{wmr dynamics}
\end{equation}
Thus, the input-output linearized dynamics take the form of two decoupled integrators.
The following lemma shows that each vehicle of the form \eqref{wmr kinematics 2}, after the transformation in \eqref{wmr dynamics}, can be interpreted to satisfy OSNI system properties.

\begin{lem}
	Let ${H}_i$ be a vehicle system of the form \eqref{new kinematics wmr}. There exists a nonlinear control law $U_i=\begin{bmatrix} u_{i1} & u_{i2} \end{bmatrix}^\top \in \mathbb{R}^2$ of the form \eqref{control law},
	such that the transformed system $\widehat{H}_i$ from the new input $W_i \in \mathbb{R}^2$ to the new output $\widetilde{Y}_i$ as in \eqref{wmr dynamics}  is OSNI.
\end{lem}

\begin{proof}
Under \eqref{control law}, the resulting system takes the form of \eqref{wmr dynamics}, that is, $ \dot{\widetilde{Y}}_i = W_i $.
    Choose the positive semi-definite storage function $V_i(\widetilde{x}_i,\widetilde{y}_i)$ for the $i$-th vehicle as
	\begin{align}
		V_i(\widetilde{x}_i,\widetilde{y}_i)=0.
		\label{storage function}
	\end{align}
	 Now, differentiating \eqref{storage function} with respect to time along the trajectories of \eqref{wmr dynamics}, we obtain
	\begin{align}
		\dot{V}_i&=0\leq W_i^\top\dot{\widetilde{Y}}_i-\delta_i\Vert\dot{\widetilde{Y}}_i\Vert^2 \label{Vi dot}\\
		\nonumber& \text{[since $W_i=\dot{\widetilde{Y}}_i$ and there always exists some} \\
		\nonumber&\quad \text{$\delta_i\in(0,1]$, such that the inequality holds}].
	\end{align}
	Therefore, the system \eqref{wmr dynamics} is OSNI.
\end{proof}
Although the OSNI property is established for the transformed input and the offset point output, the heading distance $l>0$ can be considered very small relative to the vehicle geometry, effectively implying that the results for the offset points would remain valid for the vehicles.

\section{Dissipativity-Based APF Control for Vehicle Platoons}
This section presents a dissipativity-based APF control framework for the vehicle platoon. 
In realistic environments, the platoon must maneuver safely around obstacles while preserving the desired formation and maintaining closed-loop stability. To this end, attractive and repulsive potential terms are incorporated into the control law, and their corresponding potential functions are included in the storage function to construct a composite dissipativity framework for the closed-loop platoon. This formulation enables obstacle avoidance to be integrated with the OSNI-based platoon dynamics while preserving the dissipation property required for the stability analysis. 
To establish the platoon control result, we first show that the OSNI property is preserved under the considered network interconnection.

\subsection{OSNI property of the vehicle platoon}
\begin{figure}
\centering
\begin{tikzpicture}[>=latex, thick]

  \definecolor{blockblue}{RGB}{173,216,230} 
  \definecolor{arrowgreen}{RGB}{34,139,34}  
  \definecolor{arroworange}{RGB}{255,140,0} 
  \definecolor{arrowred}{RGB}{220,20,60}    
  \definecolor{textblue}{RGB}{25,25,112}    

  \filldraw[fill=blockblue, draw=black, rounded corners=5pt]
    (1.5,1.6) rectangle (3.6,3.3);

  \node[text=black] at (2.55,3.55) {$\mathcal{H}$};
  \node[text=black] at (2.55,2.45) {$\begin{matrix}
      \widehat{H}_1&&\\
      &\ddots&\\
      &&\widehat{H}_n
  \end{matrix}$};

  \draw[->, thick, draw=black] (-0.1,3.15) -- (1.5,3.15)
    node[midway, above, yshift=-2pt, text=black] {$W_1$};

  \draw[->, thick, draw=black] (-0.1,2.6) -- (1.5,2.6)
    node[midway, above, yshift=-1.5pt, text=black] {$W_2$};

  \draw[->, thick, draw=black] (-0.1,1.7) -- (1.5,1.7)
    node[midway, above, yshift=-2pt, text=black] {$W_n$}
    node[midway, above, yshift=9.5pt, text=black] {$\vdots$};

  \draw[->, thick, draw=black] (3.6,3.15) -- (5.2,3.15)
    node[midway, above, yshift=-2pt, text=black]{$\widetilde{Y}_1$};

  \draw[->, thick, draw=black] (3.6,2.6) -- (5.2,2.6)
    node[midway, above, yshift=-1.5pt, text=black]{$\widetilde{Y}_2$};

  \draw[->, thick, draw=black] (3.6,1.7) -- (5.2,1.7)
    node[midway, above, yshift=-2pt, text=black]{$\widetilde{Y}_n$}
    node[midway, above, yshift=9.5pt, text=black] {$\vdots$};

\end{tikzpicture}
\caption{Networked system $\mathcal{H}$.}
	\label{networked_system}
\end{figure}
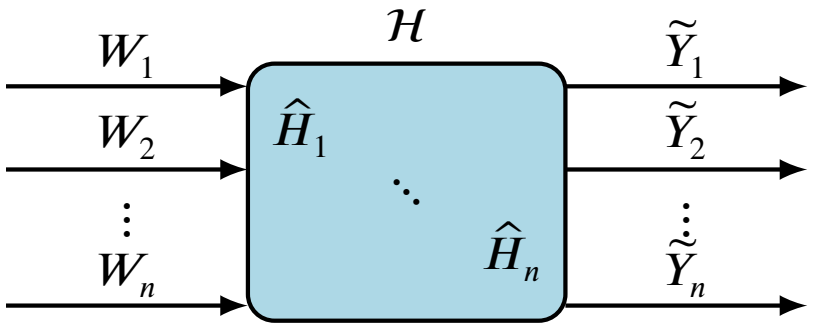

A set of $n$ vehicles, as given in \eqref{new kinematics wmr}, is considered. The distributed nonlinear control law \eqref{control law} for each vehicle ensures that the individual transformed system \eqref{wmr dynamics} satisfies the OSNI property. The networked system is composed of \(n\) subsystems \(\widehat{H}_i\), each with input \(W_i \in \mathbb{R}^2\) and output \(\widetilde{Y}_i \in \mathbb{R}^2\), for all \(i \in \{1, \dots, n\}\), as illustrated in Fig.~\ref{networked_system}. Let $W=\begin{bmatrix}
	W_1^\top ,	W_2^\top ,\dots , W_n^\top
\end{bmatrix}^\top\in\mathbb{R}^{2n}$ and $\widetilde{Y}=\begin{bmatrix}
	\widetilde{Y}_1^\top , \widetilde{Y}_2^\top , \dots , \widetilde{Y}_n^\top
\end{bmatrix}^\top\in\mathbb{R}^{2n}$
represent the input and output of the system $\mathcal{H}=\text{diag} \left(\widehat{H}_1, \cdots, \widehat{H}_n\right)$. This networked system $\mathcal{H}$ is described by the following state-space equations:
\begin{equation}
	\begin{aligned}
		\dot{\widetilde{X}}&=W,\\
		\widetilde{Y}&=\widetilde{X},
	\end{aligned}
	\label{network_system_eqn}
\end{equation}
where $\widetilde{X}=\begin{bmatrix}
	\widetilde{x}_1,~\widetilde{y}_1,\dots,\widetilde{x}_n,~\widetilde{y}_n
\end{bmatrix}^\top\in\mathbb{R}^{2n}$ is the state of $\mathcal{H}$.

The following lemma shows that the networked plant \(\mathcal{H}\) is OSNI.

\begin{lem}\label{networked OSNI}
	If $\widehat{H}_i$ is OSNI for all $ i=1,2,\dots,n$, then the networked system $\mathcal{H}= \text{diag} \left(\widehat{H}_1, \cdots, \widehat{H}_n\right)$ is also OSNI.
\end{lem}
\begin{proof}
	For an OSNI system $\widehat{H}_i$, a positive semidefinite storage function \(V_i(\widetilde{x}_i, \widetilde{y}_i)\) exists such that \eqref{Vi dot} is satisfied for all \(i = 1, \dots, n\). The storage function for the networked system \(\mathcal{H}\) is defined as ${V}=\sum_{i=1}^{n}V_i(\widetilde{x}_i,\widetilde{y}_i)\geq0$. The derivative of \(V\) with respect to time is
	\begin{align}
		\nonumber\dot{{V}}=\sum_{i=1}^{n}\dot{V}_i &\leq\sum_{i=1}^{n}\left(W_i^\top\dot{\widetilde{Y}}_i-\delta_i\Vert\dot{\widetilde{Y}}_i\Vert^2\right)\\
		&\leq W^\top\dot{\widetilde{Y}}-\delta_{\min}\Vert\dot{\widetilde{Y}}\Vert^2,
		\label{new_ISNI}
	\end{align}
	where $\delta_{\min}=\min\{\delta_1,\delta_2,\dots,\delta_n\}>0$. Therefore, as per Definition \ref{OSNI}, the networked system $\mathcal{H}$ is OSNI.
\end{proof}
The OSNI interpretation of the networked plant serves a specific purpose. This helps to integrate the APF terms into a single dissipativity framework to establish formation convergence (see Remark~\ref{rem:osni_interpretation}).

\subsection{Dissipativity-Based APF Controller Design}
To enable safe navigation in the presence of obstacles, an artificial potential field (APF)-based control term is incorporated into the distributed platoon controller such that its contributions can be incorporated into the storage function associated with the OSNI dissipation inequality. The attractive potential term guides the vehicles toward the desired trajectory and formation, while the repulsive potential term generates an avoidance action to prevent collisions with obstacles. This construction allows obstacle avoidance to be integrated while preserving the stability properties of the resulting closed-loop system.

Consider that the platoon consists of $n$ vehicles, and they are connected via an undirected communication graph.
The matrix \(\mathcal{B} = \mathrm{diag}(b_1,\ldots, b_n)\) describes the connection of each vehicle to the reference trajectory $r(t)$, with \(b_i = 1\) when the \(i\)-th vehicle is linked to the reference and \(b_i = 0\) otherwise. The matrix $\mathcal{B}$ is essential for anchoring the platoon to the desired reference trajectory. We assume at least one vehicle is pinned, resulting in the augmented Laplacian $L_a=L_n+\mathcal{B} \succ 0$.

Let $r\in C^1([t_0,\infty);\mathbb R^2)$ have bounded derivative, and let the constant offsets $X_{f_i}\in\mathbb R^2$ specify the nominal spacing to be maintained between adjacent vehicles. Therefore, $r+X_{f_i}$ denotes the desired position for the $i$-th vehicle. Set $X_f=[X_{f_1}^\top,\ldots,X_{f_n}^\top]^\top$. 
\subsubsection{The attractive potential}
For the \(i\)-th vehicle, the attractive potential field function with respect to the reference \((r+X_{f_i})\) is defined as
\begin{align}
\nonumber
\hspace{-0.5cm}V_{{\rm att},i}
=&-\frac{k}{4}\sum_{j=1}^{n}a_{ij}
\Big(
\left(\widetilde{Y}_i-X_{f_i}\right)
-
\left(\widetilde{Y}_j-X_{f_j}\right)
\Big)^\top
\\
\nonumber&\quad\times
\Big(
\left(\widetilde{Y}_i-X_{f_i}\right)
-
\left(\widetilde{Y}_j-X_{f_j}\right)
\Big)\\
&\quad-\frac{k}{2}b_i
\left(
\widetilde{Y}_i-r-X_{f_i}
\right)^\top
\left(
\widetilde{Y}_i-r-X_{f_i}
\right),
\label{attracted potential function 1}
\end{align}
where \(k<0\) is a scalar gain to be appropriately designed, $\widetilde{Y}_i$ is defined in \eqref{wmr dynamics}, \(a_{ij}\) denotes the \((i,j)\)-th element of the adjacency matrix, and \(b_i\) is the \(i\)-th diagonal element of the matrix \(\mathcal{B}\).
Define the tracking error of the \(i\)-th vehicle as \(e_i=\widetilde{Y}_i-r-X_{f_i}\in\mathbb{R}^2\). The stacked tracking error as
\begin{equation}
e=\widetilde{Y}-\mathbf{1}_n\otimes r-X_f,
\label{error_new}
\end{equation}
where $\widetilde{Y}$ is defined in \eqref{network_system_eqn}. Thus, $e=\begin{bmatrix}
e_1^\top, e_2^\top, \cdots, e_n^\top
\end{bmatrix}^\top$. Moreover, since the reference trajectory \(r\) is common to all vehicles, $(\widetilde{Y}_i-X_{f_i})-(\widetilde{Y}_j-X_{f_j})=e_i-e_j$.
Accordingly, the total attractive potential field of the vehicle network with respect to the reference \(\mathbf{1}_n\otimes r+X_f\) is given by
\begin{align}
\nonumber
V_{{\rm att}}
&=\sum_{i=1}^{n}V_{{\rm att},i}\\
\nonumber
&=-\frac{k}{4}\sum_{i=1}^{n}\sum_{j=1}^{n}
a_{ij}(e_i-e_j)^\top (e_i-e_j)-\frac{k}{2}\sum_{i=1}^{n}b_i e_i^\top  e_i\\
\nonumber
&=-\frac{k}{2}e^\top(L_n\otimes I_2)e-\frac{k}{2}e^\top(\mathcal{B}\otimes I_2)e\\
&=-\frac{k}{2}e^\top(L_a\otimes I_2)e,
\label{attracted potential function 2}
\end{align}
where \(L_a=L_n+\mathcal{B}\). Since each vehicle position is represented in the two-dimensional Cartesian space, the Kronecker product $L_a\otimes I_2$ extends the graph Laplacian to the stacked position error vector $e\in\mathbb{R}^{2n}$.
The attractive force exerted on the platoon is obtained as the negative gradient of the attractive potential field defined in \eqref{attracted potential function 2}, i.e.,
\begin{align}
    W_{{\rm att}}
    =-\nabla V_{{\rm att}}
    =k(L_a\otimes I_2)e.
    \label{attracted control law}
\end{align}
It is evident from the above relations that the magnitude of the attractive force increases with the increase in the error between the outputs of the vehicles and the desired reference signal, and vanishes smoothly when $\widetilde{Y}=\mathbf{1}_n\otimes r+X_f$.

\subsubsection{The repulsive potential}
Consider a static circular obstacle with centre \(p_o=\begin{bmatrix} x_o, y_o \end{bmatrix}^\top\) and radius \(r_o\). Let the position of the \(i\)-th vehicle, whose dynamics are described in \eqref{wmr dynamics}, be $p_i = \begin{bmatrix} \widetilde{x}_i , \widetilde{y}_i \end{bmatrix}^\top$.
The Euclidean distance between the $i$-th vehicle and the centre of obstacle is given by
\begin{equation}
	\rho_i := \Vert p_i - p_o \Vert = \sqrt{(\widetilde{x}_i - x_o)^2 + (\widetilde{y}_i - y_o)^2}.
\end{equation}
The repulsive potential field function associated with the \(i\)-th vehicle is defined as
\begin{equation}
	V_{{\rm rep},i} =
	\begin{cases}
		\dfrac{\eta}{2} \left( \dfrac{1}{\rho_i-\rho_{\mathrm{safe}}} - \dfrac{1}{\rho_0-\rho_{\mathrm{safe}}} \right)^2, & \rho_i < \rho_0, \\[6pt]
		0, & \rho_i \ge \rho_0,
	\end{cases}
	\label{repulsive potential function}
\end{equation}
where $\eta > 0$ is a repulsion gain, $\rho_0 (> r_o)$ defines the sensing or influence range, and $\rho_{\mathrm{safe}}> r_o$ denotes the minimum safety distance from the obstacle. Accordingly, the total repulsive potential field of the vehicle network due to the obstacle is given by
\begin{align}
	V_{{\rm rep}}=\sum_{i=1}^n V_{{\rm rep},i}.
	\label{repulsive potential function2}
\end{align}
The repulsive force is the negative gradient of the repulsive potential, i.e.,
\begin{align}
	\nonumber W_{{\rm rep},i} &= -\nabla V_{{\rm rep},i}\\
	&=
	\begin{cases}
		\eta \left( \dfrac{1}{\rho_i-\rho_{\mathrm{safe}}} - \dfrac{1}{\rho_0-\rho_{\mathrm{safe}}} \right) \\\quad\quad\times\dfrac{1}{(\rho_i-\rho_{\mathrm{safe}})^2\rho_i} (p_i - p_o), & \rho_i < \rho_0, \\[6pt]
		0, & \rho_i \ge \rho_0.
	\end{cases}
	\label{repulsive control law}
\end{align}

Although the repulsive potential and force are defined piecewise
according to the obstacle influence region, \(V_{{\rm rep},i}\) is continuously
differentiable at the boundary \(\rho_i=\rho_0\). In particular, $V_{{\rm rep},i}(\rho_0)=0,$ $\lim_{\rho_i\rightarrow\rho_0^-}
	\frac{\partial V_{{\rm rep},i}}{\partial \rho_i}=0,$
which coincides with the derivative for \(\rho_i\geq\rho_0\).
Consequently, the corresponding repulsive force is continuous at the
boundary and satisfies $\lim_{\rho_i\rightarrow\rho_0^-}W_{{\rm rep},i}
	=
	0
	=
	\lim_{\rho_i\rightarrow\rho_0^+}W_{{\rm rep},i}.$

The overall repulsive force acting on the vehicle network is obtained by stacking the individual repulsive forces as
\begin{align}
	W_{{\rm rep}} = \begin{bmatrix} W_{{\rm rep},1}^\top,~ W_{{\rm rep},2}^\top,~ \dots,~ W_{{\rm rep},n}^\top \end{bmatrix}^\top.
	\label{repulsive control law 2}
\end{align}
The repulsive force is activated only when the \(i\)-th vehicle enters the obstacle influence region (\(\rho_i<\rho_0\)) and increases monotonically as the vehicle approaches the prescribed safety distance \(\rho_{\mathrm{safe}}\). The factor $\dfrac{1}{(\rho_i-\rho_{\mathrm{safe}})^2\rho_i}$ further amplifies the repulsive force as \(\rho_i\) decreases, while the vector \((p_i-p_o)\) ensures that it is directed radially away from the obstacle center. Consequently, the repulsive force vanishes smoothly at the boundary of the obstacle-sensing region (\(\rho_i=\rho_0\)) and becomes increasingly dominant as the vehicle approaches the prescribed safety distance from the obstacle.

\subsubsection{Overall Controller Design}
The overall control input is obtained by combining the attractive, repulsive, and reference feedforward components as
\begin{align}
	\nonumber W&=W_{{\rm att}}+W_{{\rm rep}}+\left(\mathbf{1}_n\otimes\dot{r}\right)\\
    &=k(L_a\otimes I_2)e+W_{{\rm rep}}+\left(\mathbf{1}_n\otimes\dot{r}\right),
	\label{platoon_control_law_2}
\end{align}
where \(W_{{\rm att}}\) is responsible for trajectory tracking and formation maintenance, \(W_{{\rm rep}}\) provides obstacle avoidance, and \(\mathbf{1}_n\otimes\dot{r}\) provides the feedforward action associated with the time-varying reference trajectory. Accordingly, from \eqref{network_system_eqn}, \eqref{error_new}, and \eqref{platoon_control_law_2}, the resulting error dynamics is derived as
\begin{align}
 \dot{e}=k(L_a\otimes I_2)e+W_{{\rm rep}}.
    \label{error dynamics proof}
\end{align}
When all vehicles are outside the obstacle influence region, i.e., $\rho_i\geq\rho_0$ for $i=1,\ldots,n$, the repulsive input vanishes, $W_{\rm rep}=0$. The error dynamics then reduces to $\dot{e}=k(L_a\otimes I_2)e,$ and the attractive control together with the reference feedforward term governs the platoon tracking and formation regulation. In contrast, when one or more vehicles enter the obstacle influence region, i.e., $\rho_i<\rho_0$ for some $i$, the corresponding repulsive terms are activated and collectively form $W_{\rm rep}$. These terms modify the control inputs of the affected vehicles to steer them away from the obstacle while the attractive component continues to regulate the desired platoon formation and reference tracking.

\begin{remark}\label{rem:osni_interpretation}
	The construction of the controller is motivated by the compatibility between the OSNI supply rate of the transformed vehicle dynamics and the gradient structure of the APF feedback.
    For the considered vehicle model, the composite storage reduces to the sum of the attractive and repulsive potentials, and the OSNI formulation identifies the cancellation of the feedback terms in its derivative.  Noting that static APF feedback paths can be interpreted in the generalized NI framework, we were initially motivated to establish the obstacle avoidance result by using the NI-OSNI interconnection theorem \cite{shi2022output}. Its direct application to guarantee stability of the interconnection, however, was not straightforward without imposing additional conditions. We, therefore, establish the required storage inequality directly through the explicit potential terms and the OSNI dissipation inequality in a dissipative framework.
\end{remark}

		

Next, we present the platoon control results for the network of vehicles \(\widehat{H}_i\), \(i=1,2,\dots,n\), in \(\mathcal{H}\).

\subsection{Obstacle safety and formation recovery}

The proposed distributed control law is applied to the networked vehicle platoon to achieve the desired formation while tracking a prescribed reference trajectory and ensuring safe navigation in the presence of obstacles. In particular, the control objective is to maintain the desired inter-vehicular spacing and attain cruising-velocity consensus while avoiding collisions with obstacles. 

The presence of obstacles introduces a repulsive component into the control input, which may prevent the formation error from converging exactly to zero. When no vehicle lies within the obstacle influence region, the repulsive component vanishes, and it can be shown that the platoon recovers accurate reference tracking, the desired inter-vehicular spacing, and cruising-velocity consensus.
For the stability analysis of the platoon, the following assumption is imposed.

\noindent\textit{Assumption I.\;} Every vehicle satisfies $\rho_i(t_0)-\rho_{\mathrm{safe}}>0 \;$ for all $i=1,\ldots, n$, that is, they initially maintain a strictly positive safety margin.

Assumption I is mild and
represents a standard collision-free initialization condition, ensuring that every vehicle starts with a non-zero safety margin from the obstacles.

\begin{theorem}
	Consider a platoon of vehicles $\widehat{H}_i$, $i=1,2,\dots,n$, described by \eqref{wmr dynamics}, in which the vehicles communicate over a connected undirected graph with at least one node pinned to the reference. 
    Let $r\in\mathbb{R}^2$ denote the reference trajectory to be tracked, and $X_f\in\mathbb{R}^{2n}$ denote the desired formation vector specifying the relative positions of the vehicles.
    Then, under Assumption I, the control law \eqref{platoon_control_law_2} with $k<0$, ensures that all vehicles maintain a safe distance from the obstacles, i.e.,
		\begin{align}
		\rho_i(t)>\rho_{\rm safe},
             \qquad t\ge t_0,\quad i=1,\ldots,n.
        \label{safety}
		\end{align}
    If, in addition, no vehicle lies within the obstacle influence region, i.e., $\rho_i(t)>\rho_0$ for all $i$ and for all $t>t_*\ge t_0$, then the platoon achieves asymptotic tracking of the prescribed reference trajectory, maintains the desired inter-vehicular spacing, and attains cruising-velocity consensus.
\end{theorem}

    \begin{proof}
	Use the OSNI storage $V\equiv 0$ that satisfies \eqref{new_ISNI} and let a combined storage function for the overall closed-loop system be defined as
	\begin{align}
		\mathcal{S}=V+V_{{\rm att}}+V_{{\rm rep}},
		\label{storage function 2}
	\end{align}
	where $V_{{\rm att}}$ and $V_{{\rm rep}}$ are the non-negative functions defined in \eqref{attracted potential function 2} and \eqref{repulsive potential function2}, respectively. Differentiating \eqref{storage function 2} along the system trajectories yields
    \begin{align*}
    \dot{\mathcal{S}} &= \dot{V} + \dot{V}_{\text{att}} + \dot{V}_{\text{rep}} \\
    &\le W^\top \dot{\widetilde{Y}} - \delta_{\min} \|\dot{\widetilde{Y}}\|^2 - W_{\text{att}}^\top \dot{e} - W_{\text{rep}}^\top \dot{\widetilde{Y}} \\
    &= \left(W_{\text{att}} + W_{\text{rep}} + 1_n \otimes \dot{r}\right)^\top \dot{\widetilde{Y}} - \delta_{\min} \|\dot{\widetilde{Y}}\|^2 \\
    &\quad- W_{\text{att}}^\top \left(\dot{\widetilde{Y}} - 1_n \otimes \dot{r}\right) - W_{\text{rep}}^\top \dot{\widetilde{Y}} \\
    &= \left(1_n \otimes \dot{r}\right)^\top \dot{\widetilde{Y}} - \delta_{\min} \|\dot{\widetilde{Y}}\|^2 + W_{\text{att}}^\top \left(1_n \otimes \dot{r}\right) \\
    &= \left(1_n \otimes \dot{r}\right)^\top W - \delta_{\min} \|W\|^2 + \left(1_n \otimes \dot{r}\right)^\top W_{\text{att}} \\
    &= \left(1_n \otimes \dot{r}\right)^\top W - \delta_{\min} \|W\|^2 + \left(1_n \otimes \dot{r}\right)^\top W_{\text{att}}.
    \end{align*}
    Using Young's Inequality \cite{khalil2002nonlinear}, $\left(1_n \otimes \dot{r}\right)^\top W \le \frac{\delta_{\min}}{2} \|W\|^2 + \frac{1}{2 \delta_{\min}} \|1_n \otimes \dot{r}\|^2$ for $\delta_{\rm min}>0$, and $\left(1_n \otimes \dot{r}\right)^\top W_{\text{att}} \le \frac{\gamma}{2} \|W_{\text{att}}\|^2 + \frac{1}{2\gamma} \|1_n \otimes \dot{r}\|^2$ for $\gamma>0$.    
    Therefore, substituting these bounds back into $\dot{\mathcal{S}}$ yields
    \begin{align*}
    \hspace{-0.8cm}\dot{\mathcal{S}} &\le -\frac{\delta_{\min}}{2} \|W\|^2 + \frac{\gamma}{2} \|W_{\text{att}}\|^2 + \left( \frac{1}{2 \delta_{\min}}+ \frac{1}{2\gamma} \right) \|1_n \otimes \dot{r}\|^2
    \end{align*}
    on any fixed finite interval $[t_0,T]$ within the maximal interval of existence.
    Since $\dot r$ is bounded, there exists a finite constant $\bar{\alpha}_T>0$ such that
    $\|1_n \otimes \dot{r}\| \le\bar{\alpha}_T, $ almost everywhere on $ [t_0,T]$. Define $d_T:=
    \left(\frac{1}{2\delta{\min}}+\frac{1}{2\gamma}\right)
    \bar{\alpha}_T^2$. Therefore, we obtain
    \begin{equation*}
    \dot{\mathcal{S}} \le -\frac{\delta_{\min}}{2} \|W\|^2 + \frac{\gamma}{2} \|W_{\text{att}}\|^2 + d_T.
    \end{equation*}
    Let $ \Lambda:=-k\lambda_{\min}(L_a)>0$. Since $\mathcal{S}\ge V_{\rm att}\ge\frac{ \Lambda}{2}\|{e}\|^2$, it follows that $\|e\|\leq\sqrt{\frac{2\mathcal{S}}{\Lambda}}.$ Moreover, since $W_{\mathrm{att}}=k(L_a\otimes I_2)e$, it follows that $\|W_{\rm att}\|\leq \|k(L_a\otimes I_2)\|\|e\|\leq\|k(L_a\otimes I_2)\|\sqrt{\frac{2\mathcal{S}}{\Lambda}}.$
     Consequently,
    \begin{equation}
         \dot{\mathcal{S}} \le  \frac{\gamma\|k(L_a\otimes I_2)\|^2}{\Lambda}\mathcal{S}+ d_T.
          \label{eq:Sdot-linear}
    \end{equation}
    Hence, by Gr\"onwall's inequality \cite{walter1998ordinary}, $\mathcal{S}(t)$ remains finite on every finite interval $[t_0,T]$.
    
    By Assumption I, $\rho_i(t_0)>\rho_{\rm safe},~\forall i=1,\ldots,n,$
    so the initial condition lies in the open safe set
    \[
    \mathcal{D}
    :=
    \left\{
    \widetilde{Y}:
    \rho_i>\rho_{\rm safe},
    \ i=1,\ldots,n
    \right\}.
    \]
    Hence, the closed-loop system is well-defined at the initial time. We now show that the solution cannot reach the boundary of $\mathcal{D}$ in finite time. Suppose, to the contrary, that for some vehicle $i$, $\rho_i \to \rho_{\text{safe}}$ at a finite time $T$. From \eqref{repulsive potential function}, $V_{\mathrm{rep},i}\to\infty $. Since $\mathcal{S}\geq V_{\mathrm{rep},i},$ this would imply $\mathcal{S}\to \infty$, which contradicts the finite-horizon bound on $\mathcal{S}$, established above.  Therefore, for every finite $T>t_0$, there exists $\delta_T>0$ such that
    \begin{equation}
     \rho_i(t)\ge\rho_{\rm safe}+\delta_T,
     \qquad t\in[t_0,T],\quad i=1,\ldots,n.
     \label{eq:finite-horizon-margin}
    \end{equation}
    The same finite-horizon estimate bounds $e$ on $[t_0,T]$. Furthermore, since $\dot{r}$ is bounded, $r(t)$ is bounded on every finite interval. Hence, $\widetilde Y$ is bounded on $[t_0,T]$. Therefore, the system state remains in a compact subset of the open safe domain over $[t_0,T]$. On this compact set, the repulsive input is bounded and locally Lipschitz. Therefore, by the standard continuation theorem \cite{walter1998ordinary}, the solution of \eqref{error dynamics proof}
    is forward complete, and
    \begin{equation}
    \rho_i(t)>\rho_{\mathrm{safe}},
    \qquad
    \forall\,t\geq t_0,\quad i=1,\ldots,n.
    \label{eq:safety}
\end{equation}

	Next, consider the case in which no vehicle lies within the obstacle influence region, i.e., $\rho_i(t)>\rho_0,~\forall i,~\forall t\geq t_*$. In this case, $W_{{\rm rep}}=0,~\forall t\geq t_*$
	and \eqref{error dynamics proof} reduces to
	\begin{align}
		\dot{e}=k(L_a\otimes I_2)e.
        \label{e_dot}
	\end{align}
    Since $L_a\succ 0$ and $k<0$, it follows that $k(L_a\otimes I_2)\prec0$. Therefore,
    \begin{equation}
    	\|e(t)\|
    	\leq
    	e^{k\lambda_{\min}(L_a)(t-t_*)}
    	\|e(t_*)\|.
    	\label{asymptotic error convergence}
    \end{equation}
    Since $k\lambda_{\min}(L_a)<0$, it follows that $e(t)\rightarrow0$.
	Moreover, since $e\rightarrow0$ and $W_{{\rm att}}
		=k(L_a\otimes I_2)e,$
	it follows that $W_{{\rm att}}\rightarrow0$. Furthermore,
	\begin{align*}
		W_{{\rm att}}
		&=k(L_n\otimes I_2)e+k(\mathcal{B}\otimes I_2)e\\
		&=k(L_n\otimes I_2)(\widetilde{Y}-X_f)
		+k(\mathcal{B}\otimes I_2)e,
	\end{align*}
	where $(L_n\otimes I_2)(\mathbf{1}_n\otimes r)=0$ follows from $L_n\mathbf{1}_n=0$. Since $e\rightarrow0$, we have $(\mathcal{B}\otimes I_2)e\rightarrow0,$ and consequently $(L_n\otimes I_2)(\widetilde{Y}-X_f)\rightarrow0.$
	This implies that the relative positions of the vehicles asymptotically satisfy the desired formation constraints. In addition, $(\mathcal{B}\otimes I_2)e\rightarrow0$
	implies that the vehicles connected to the reference generator asymptotically track the prescribed reference trajectory. Since $e\rightarrow0$, it follows from \eqref{e_dot} that $\dot e\rightarrow0$, which establishes asymptotic cruising-velocity consensus with the reference velocity.
\end{proof}

 \begin{remark}[Finite-time escape from the obstacle influence region]
	The stability analysis above guarantees the safety condition
	$\rho_i>\rho_{\mathrm{safe}}$, but does not, by itself, guarantee that a vehicle exits the obstacle influence region in finite time. However, the feedback structure suggests that suitable design of the repulsion gain $\eta$ could be crucial in ensuring finite-time exit from the obstacle region. A detailed analysis on this aspect is not included in this paper.
\end{remark}


\begin{remark}
	To avoid complicating the analysis and for the sake of clarity, the presented results only consider single obstacle. Nevertheless, the proposed framework can be directly extended to multiple obstacles by augmenting the repulsive potential with the corresponding obstacle-wise potential functions. In particular, for $N_o$ obstacles, the total repulsive potential can be constructed as
	$
		V_{{\rm rep}}=\sum_{j=1}^{N_o}V_{{\rm rep}}^{(j)},
	$
	with the associated repulsive input given by
	$
		W_{{\rm rep}}=\sum_{j=1}^{N_o}W_{{\rm rep}}^{(j)}.
	$
	Accordingly, the same composite storage-function and dissipativity-based analysis remains applicable.
\end{remark}

	\begin{remark}
			The proposed control strategy is also applicable to vehicle platoons in which participating vehicles have different sizes and shapes. Since the formation specification is captured through the formation tracking vector $X_f$, variations in vehicle geometry can be systematically incorporated by adjusting $X_f$. This enables each vehicle to maintain safe spacing and formation objectives consistent with its physical footprint, while ensuring cooperative stability and collision-free platooning behavior.	
	\end{remark}

	
\section{Input-to-State String Stable Platooning}    
    To characterize the robustness of the proposed platoon control scheme against external disturbances, a string stability
    analysis is presented in this section.
    
    For the subsequent analysis to show that the proposed control law \eqref{platoon_control_law_2} guarantees string stability, the obstacle-induced repulsive input is assumed to be bounded uniformly over the platoon length,
    i.e., $\|W_{\rm rep}(t)\|\leq \overline{W}_{\rm rep}<\infty,~ \forall t\geq t_0$. From \eqref{network_system_eqn} and \eqref{platoon_control_law_2}, the closed-loop dynamics of the networked platoon can be represented as
	\begin{align*}
        \dot{\widetilde{X}}
        =
        \dot{\widetilde{Y}}
        =
        k(L_a\otimes I_2)e+\left(\mathbf{1}_n\otimes\dot{r}\right)+W_{\rm rep}.
    \end{align*}
	where $e=\widetilde{Y}-(\mathbf{1}_n\otimes r+X_f)$.
	To analyze string stability, let $\zeta\in\mathcal L_\infty([t_0,\infty);\mathbb R^{2n})$ be a disturbance acting on the control input of the networked vehicles. The perturbed closed-loop dynamics then becomes
	\begin{align}
		\dot{\widetilde{X}}=k(L_a\otimes I_2)e+\left(\mathbf{1}_n\otimes\dot{r}\right)+W_{\rm rep}+\zeta.
		\label{closed-loop system}
	\end{align}
    We consider the disturbance to be bounded in the sense that the stacked Euclidean norm $\|\zeta\|_{\infty,[t_0,t]}=\mathrm{ess\,sup}_{s\in[t_0,t]}\|\zeta(s)\|$ has a finite upper bound.
	Our objective is to show that the formation error remains bounded in the presence of the disturbance, and that disturbance effects do not amplify along the platoon. Thus, we proceed by analyzing the collective error dynamics of the platoon, which is derived as
	\begin{align}
        \dot{e}
        &=\dot{\widetilde{Y}}-(\mathbf{1}_n\otimes\dot{r})=k(L_a\otimes I_2)e+W_{\rm rep}+\zeta.
        \label{error dynamics}
    \end{align}
    \begin{defn}[\cite{feng2019string}]\label{ISSS dfn}
        A platoon system whose dynamics is described by \eqref{error dynamics} is considered input-to-state string stable (ISSS) if
        there exist a class \(\mathcal{KL}\) function \(\beta\), and a class \(\mathcal{K}\) function \(\gamma\), independent of $n$,
        and positive constants \(l_1, l_2\) satisfying
		$\Vert e(t_0)\Vert<l_1,\quad\text{and}\quad\Vert \zeta(\cdot)\Vert_{\infty,[t_0,t]}<l_2,$
        such that the following inequality holds:
	\begin{equation}
		\Vert e(t)\Vert\leq\beta \left(\Vert e(t_0)\Vert,t-t_0\right)+\gamma\left(\Vert \zeta(\cdot)\Vert_{\infty,[t_0,t]}\right),\;\forall t\geq t_0.
	\end{equation}
    \end{defn}
    We call the system \emph{practical} ISSS if the right-hand side of the above inequality permits an additional residual $c\ge 0$ as
	\begin{equation}
		\Vert e(t)\Vert\leq\beta \left(\Vert e(t_0)\Vert,t-t_0\right)+\gamma\left(\Vert \zeta(\cdot)\Vert_{\infty,[t_0,t]}\right)+c,\;\forall t\geq t_0.
	\end{equation}    
	

The following lemma establishes a lower bound on the minimum eigenvalue of the augmented Laplacian that is independent of the platoon length for the periodically pinned bidirectional predecessor-following topology. Here, periodic pinning means that selected vehicles belonging to the periodically pinned set are directly connected to the reference trajectory.

\begin{lem}
\label{lem:pinning-certificate}
Consider the bidirectional predecessor-following path graph on the nodes ${1,\ldots,n}$ with unit edge weights and, for a fixed integer $m\ge2$, the periodically pinned set
\begin{equation}
\mathcal P_n=\{1,1+m,1+2m,\ldots\}\cap\{1,\ldots,n\},
\label{eq:pin-set}
\end{equation}
where each pinned node has pinning gain $b_p(=1)$. Define $\kappa_m=1+\frac{b_pm}{4},
~\text{and}~
\sigma_m=\frac{b_p}{2m\kappa_m}.$
Then, for every $n\ge2$, there exists $v\in\mathbb R^n$ such that $1\le v_i\le\kappa_m,~\text{and}~
L_av\ge\sigma_m v$
componentwise. Consequently,
\begin{equation}
\lambda_{\min}(L_a)\ge\sigma_m
=\frac{b_p}{2m\kappa_m}>0.
\label{eq:eigenvalue-lower-bound}
\end{equation}
\end{lem}

\begin{proof}
Let $ \beta=\dfrac{b_p}{4m}.$ Consider two consecutive pinned nodes $p$ and $p+m$. For $d=0,\ldots,m$, define
\begin{equation}
 v_{p+d}=1+\beta d(m-d).
 \label{eq:v-complete-cell}
\end{equation}
In particular, \(v_p=v_{p+m}=1\). For every unpinned node strictly between the two consecutive pinned nodes, i.e., for \(d=1,\ldots,m-1\), direct substitution into \eqref{eq:v-complete-cell} gives
\begin{equation*}
 2v_{p+d}-v_{p+d-1}-v_{p+d+1}=2\beta,
\end{equation*}
and it follows that
\begin{equation}
 (L_av)_{p+d}=2\beta=\frac{b_p}{2m}.
 \label{eq:La-v-interior}
\end{equation}
Let $p_*$ denote the last pinned node and let $\mathscr{h}=n-p_*<m$. If $\mathscr{h}>0$, define
\begin{equation}
 v_{p_*+d}=1+\beta d(2\mathscr{h}+1-d),
 \qquad d=0,\ldots,\mathscr{h}.
 \label{eq:v-tail}
\end{equation}
For every interior tail node, i.e., \(d=1,\ldots,\mathscr{h}-1\), the second difference of \(v\) is
\[
2v_{p_*+d}-v_{p_*+d-1}-v_{p_*+d+1}=2\beta.
\]
At the terminal node \(n=p_*+\mathscr{h}\), which has only one neighbor,
\begin{equation*}
 v_{p_*+\mathscr{h}}-v_{p_*+\mathscr{h}-1}=2\beta.
\end{equation*}
Hence, every unpinned node in the final tail, including the terminal node, satisfies
\begin{equation}
 (L_av)_{p_*+d}=2\beta=\frac{b_p}{2m}.
 \label{eq:La-v-tail}
\end{equation}
At a pinned node $p$, $v_p=1$, and
\begin{equation}
 (L_av)_p=b_p+\sum_{j\in\mathcal N_p}(1-v_j),
 \label{eq:pinned-row}
\end{equation}
where $\mathcal N_p$ is the neighbor set of the pinned node $p$.
For a pinned node that is not the last pinned node, each unpinned neighbor lies in a complete interval between two consecutive pinned nodes $p$ and $p+m$. Specifically, such a neighbor is either \(j=p+1\) or \(j=p+m-1\). Hence, by \eqref{eq:v-complete-cell}, $v_j-1=\beta d(m-d)
=\beta(m-1)$, with $d=1$ or $d=m-1$. Therefore,
\begin{equation*}
v_j-1\le\beta(m-1).
\end{equation*}
For the last pinned node \(p_*\), if \(\mathscr{h}>0\), the first node of the final tail is \(j=p_*+1\). From \eqref{eq:v-tail},
\[
v_{p_*+1}-1=2\beta\mathscr{h}\le2\beta(m-1),
\]
where \(\mathscr{h}\le m-1\). Thus, the left unpinned neighbor of \(p_*\), if present, contributes at most \(\beta(m-1)\), while the first node of the final tail, if present, contributes at most \(2\beta(m-1)\). Consequently, the total adverse contribution at the last pinned node is bounded by
\begin{equation*}
    \beta(m-1)+2\beta(m-1)=3\beta(m-1).
\end{equation*}
It follows that, for every pinned node \(p\),
\begin{equation}
\begin{aligned}
(L_av)_p
&\ge b_p-3\beta(m-1)=\frac{b_p(m+3)}{4m}\ge\frac{b_p}{2m}.
\end{aligned}
\label{eq:pinned-lower-bound}
\end{equation}
Together, \eqref{eq:La-v-interior}, \eqref{eq:La-v-tail}, and
\eqref{eq:pinned-lower-bound} establish
\begin{equation}
 (L_av)_i\ge\frac{b_p}{2m},\qquad i=1,\ldots,n.
 \label{eq:Lav-one}
\end{equation}

It remains to establish a uniform bound on $v$. For a complete interval between two consecutive pinned nodes, $d(m-d)
=\frac{m^2}{4}-\left(d-\frac{m}{2}\right)^2
\le\frac{m^2}{4}<m^2$, it follows that $v_{p+d}\le1+\beta m^2.$ For the final tail, $d(2\mathscr{h}+1-d)
\le\mathscr{h}(\mathscr{h}+1)$, where $0\le d\le\mathscr{h}$. Since $\mathscr{h}\leq m-1$, it follows that $\mathscr{h}(\mathscr{h}+1)< m^2$. Hence, $v_{p_*+d}<1+\beta m^2.$ Combining the complete-interval and final-tail bounds, and noting that $v_i\ge1$ in both constructions, gives
\begin{equation}
1\le v_i\le1+\beta m^2
=1+\frac{b_pm}{4}
=\kappa_m.
\label{eq:v-uniform-bound}
\end{equation}
Since $v_i\le\kappa_m$, \eqref{eq:Lav-one} implies
\begin{equation}
(L_av)_i
\ge\frac{b_p}{2m}
\ge\frac{b_p}{2m\kappa_m}v_i
=\sigma_m v_i,
\qquad i=1,\ldots,n.
\end{equation}
Thus, $L_av\ge\sigma_m v$ componentwise. Since \(L_a\) is positive-definite symmetric matrix, the existence of a positive vector \(v\) satisfying
\(L_av\ge\sigma_m v\) implies
\begin{equation}
\lambda_{\min}(L_a)\ge\sigma_m
=\frac{b_p}{2m\kappa_m}>0.
\end{equation}
Hence, the smallest eigenvalue of \(L_a\) admits a positive lower bound that is independent of the platoon length \(n\).
\end{proof}
	
The above uniform spectral certificate for the augmented Laplacian matrix $L_a$ helps to prove string stability of the vehicle platoon. The following result shows that the network platoon system \eqref{error dynamics} is ISSS for bounded initial conditions and bounded disturbances.
	
\begin{theorem}\label{proposition_practical_isss}
    Consider the perturbed closed-loop error dynamics \eqref{error dynamics} for a platoon of vehicles $\widehat{H}_i$, $i=1,2,\dots,n$, described by \eqref{wmr dynamics}, in which the vehicles are interconnected through a bidirectional predecessor-following topology, with periodic pinning as defined in \eqref{eq:pin-set} with pinning gain $b_p(=1)$.
    Suppose that the initial formation error and the input disturbance satisfy $\|e(t_0)\|<l_1,~
	\|\zeta\|_{\infty,[t_0,t]}<l_2,$ respectively,
	where $l_1,l_2>0$. Let $k<0$ be the feedback gain. Then, the formation error $e(t)$ governed by \eqref{error dynamics} is practical ISSS with respect to the bounded exogenous disturbance $\zeta$.
\end{theorem}
	\begin{proof}
    The perturbed closed-loop error dynamics is defined in \eqref{error dynamics}. 
    By Lemma 3, $\lambda_{\rm min}(L_a)\geq\sigma_m=\dfrac{b_p}{2m\kappa_m}>0$ is independent of platoon length $n$. Hence, 
    $Q=k(L_a\otimes I_2)\preceq k\sigma_m I_{2n}$ since $k<0$. Let $\Lambda:=k\sigma_m$. From \eqref{error dynamics}, the error dynamics can be written as
    \[
    \dot e=Qe+W_{\rm rep}+\zeta.
    \]  
    For $e\neq0$, along the absolutely continuous solution, we get
    \begin{align}
    \nonumber \dfrac{\rm d}{\mathrm{d} t}\|e\|
		&\leq\frac{e^\top Qe}{\|e\|}+\frac{e^\top \|W_{\rm rep}\|}{\|e\|}+\frac{e^\top \|\zeta\|}{\|e\|}\\
		&\leq \Lambda\|e\|+\|W_{\rm rep}\|+\|\zeta\|
        \label{new error}
    \end{align}
    almost everywhere.
    Consequently, by the comparison lemma \cite{khalil2002nonlinear},
	\begin{align}
		\nonumber\|e(t)\|
		&\leq
		e^{\Lambda(t-t_0)}\|e(t_0)\|+\int_{t_0}^{t}
		e^{\Lambda(t-\tau)}\|W_{\rm rep}(\tau)\|
		\,d\tau\\
        \nonumber&\qquad+\int_{t_0}^{t}
		e^{\Lambda(t-\tau)}\|\zeta(\tau)\|
		\,d\tau\\
		\nonumber&\leq
		e^{\Lambda(t-t_0)}\|e(t_0)\|
		+\frac{\overline{W}_{\rm rep}}{|\Lambda|}
		\left(1-e^{\Lambda(t-t_0)}\right)\\
        \nonumber&\qquad+\frac{\Vert \zeta\Vert_{\infty,[t_0,t]}}{|\Lambda|}
		\left(1-e^{\Lambda(t-t_0)}\right)\\
        &\leq
		e^{\Lambda(t-t_0)}\|e(t_0)\|
		+\left(\frac{\Vert \zeta\Vert_{\infty,[t_0,t]}+\overline{W}_{\rm rep}}{|\Lambda|}\right).
        \label{error}
	\end{align}
        Define $\beta\left(\Vert e(t_0)\Vert,t-t_0\right)=e^{\Lambda(t-t_0)}\|e(t_0)\|$, which is a class $\mathcal{KL}$ function since $\Lambda<0$; $\gamma\left(\Vert \zeta\Vert_{\infty,[t_0,t]}\right)=\dfrac{\Vert \zeta\Vert_{\infty,[t_0,t]}}{|\Lambda|}$ is a class $\mathcal{K}$ function; and $ c=\dfrac{\overline{W}_{\rm rep}}{|\Lambda|}\ge 0 $. Therefore, from \eqref{error},
		\begin{equation}
			\Vert e(t)\Vert\leq \beta\left(\Vert e(t_0)\Vert,t-t_0\right)+\gamma\left(\Vert \zeta\Vert_{\infty,[t_0,t]}\right)+c,~\forall t\geq t_0.
			\label{error_ISS}
		\end{equation}
        Since $\Lambda=k\sigma_m =\dfrac{k b_p}{2m\kappa_m}<0$ and $\sigma_m$ is independent of the platoon length $n$, so are $\beta$ and $\gamma$. Therefore, according to Definition~\ref{ISSS dfn}, the networked platoon system is practical ISSS with respect to the bounded exogenous disturbance $\zeta$.
	\end{proof}


\begin{remark}
    Due to the possible presence of obstacles, standard ISSS claim cannot be made in general. Even for $\zeta=0$, the residual $c$ does not vanish for the obstacle-active case, i.e., if $\overline{W}_{\rm rep}>0$.
\end{remark}

\begin{corollary}\label{cor:inactive}
	Under the graph and gain conditions of Theorem~\ref{proposition_practical_isss}, if $W_{\rm rep}(t)=0$ for all $t\ge t_*$, then the platoon system is ISSS. In addition, if $\zeta=0$ on that interval, then the desired platoon formation is achieved with exponential convergence.
\end{corollary}
\begin{proof}
    Putting $W_{\rm rep}(t)=0$ yields
    \[
	\|e(t)\|\le e^{\Lambda(t-t_*)}\|e(t_*)\|+
	\frac{1-e^{\Lambda(t-t_*)}}{|\Lambda|}\|\zeta\|_{\infty,[t_*,t]},
	\] which matches the standard ISSS certificate. Additionally, $\zeta=0$ gives $
		\|e(t)\|
		\leq
		e^{\Lambda(t-t_0)}\|e(t_0)\|,
	$
	which shows that $e(t)\rightarrow0$ exponentially as $t\rightarrow\infty$. 
\end{proof}

	
	\section{Illustrative Example}
\begin{figure}
		\centering
		\begin{tikzpicture}[->, thick, node distance=1.5cm]
			
			\definecolor{myred}{RGB}{220,50,47}
			\definecolor{mygreen}{RGB}{133,153,0}
			\definecolor{myblue}{RGB}{38,139,210}
			\definecolor{myorange}{RGB}{203,75,22}
			
			\node[circle, draw=black, fill=red!30, minimum size=0.8cm] (n1) at (2.3,0) {\textbf{2}};
			\node[circle, draw=black, fill=purple!30, minimum size=0.8cm] (n2) at (-1.3,0) {\textbf{4}};
			\node[circle, draw=black, fill=yellow!30, minimum size=0.8cm] (n3) at (0.5,0) {\textbf{3}};
			\node[circle, draw=black, fill=myblue!30, minimum size=0.8cm] (n4) at (4.1,0) {\textbf{1}};
			
			\draw[<->, black] (n1) -- (n4);
			\draw[<->, black] (n1) -- (n3);
			\draw[<->, black] (n2) -- (n3);
			
			
			\draw[->, black] (5.1,0) -- (4.5,0)
			node[midway, right, xshift=5pt, text=black!60!black]
			{\shortstack{Reference\\Signal}};
			
		\end{tikzpicture}
		\caption{Communication graph $\mathcal{G}$ among four vehicles.}
		\label{fig_graph1}
	\end{figure}
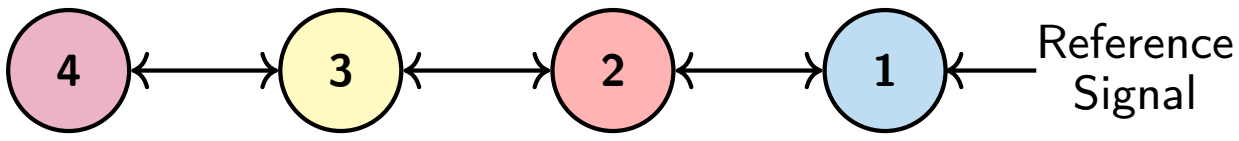

    Consider four vehicles with vehicle 1 pinned to the reference trajectory, while the remaining vehicles receive information through the communication network as shown in Fig.~\ref{fig_graph1}.
    Therefore, the stated communication matrices are
    \begin{align*}
		L_n=\begin{bmatrix}
        1&-1&0&0\\-1&2&-1&0\\0&-1&2&-1\\0&0&-1&1
		\end{bmatrix};~~~~\mathcal{B}=\begin{bmatrix}
			1&0&0&0\\0&0&0&0\\0&0&0&0\\0&0&0&0
		\end{bmatrix}.
	\end{align*}

    A circular obstacle centered at $p_0=[30,10]^\top$ with radius $r_0=2~\mathrm{m}$ is considered to be positioned near the desired trajectory. The sensing radius and minimum safety distance are set to $\rho_0=6~\mathrm{m}$ and $\rho_{\mathrm{safe}}=3~\mathrm{m}$, respectively, with repulsion gain $\eta=400$. The initial coordinates and headings of the vehicles are selected as $\begin{bmatrix}
		x_1(0),\cdots, x_4(0)
	\end{bmatrix}^\top=\begin{bmatrix}
		0,-11,-21,-41
	\end{bmatrix}^\top$ m, $\begin{bmatrix}
		y_1(0),\cdots,y_4(0)
	\end{bmatrix}^\top=\begin{bmatrix}
		9,8.5,8,7.5
	\end{bmatrix}^\top$ m, with $\phi_i=0$
    and $l=0.1~\mathrm{m}$.
	
    
    The desired longitudinal spacing is set to $10~\mathrm{m}$, yielding
    $X_f=\begin{bmatrix}
		0,0,-10,0,-20,0,-30,0
	\end{bmatrix}^\top$.
    A longitudinal external disturbance of $\zeta=6~\mathrm{m/s}$ is applied to the leader during $35~\mathrm{s}<t<40~\mathrm{s}$ to assess the robustness and string stability of the proposed controller. Assumption~I is satisfied for the considered scenario. The controller gain is selected as $k=-1$, satisfying the gain condition of Theorems~1 and~2.

\begin{figure}[pos=h]
		\centering
		\includegraphics[scale=0.5]{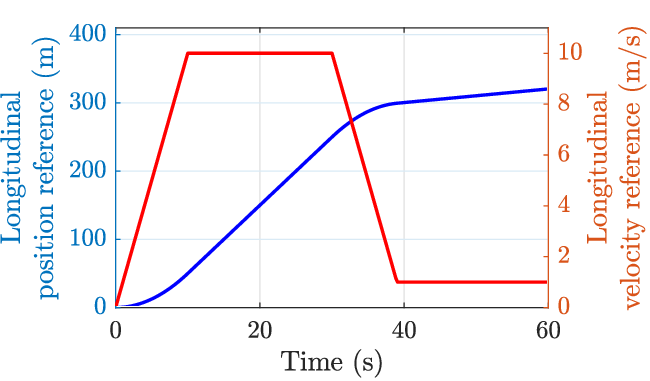}
		\caption{Reference trajectory for vehicles in longitudinal direction}
		\label{reference}
	\end{figure}

    Figure~\ref{reference} presents the desired position and velocity reference signals for the platoon. In the longitudinal direction, the desired position is obtained by integrating a trapezoidal velocity profile, resulting in a continuous trajectory that represents a realistic driving scenario. The corresponding velocity reference comprises acceleration, constant-cruising, and deceleration phases. In the lateral direction, the desired position is maintained at $10$~m, with zero reference velocity. These reference signals are used to evaluate the trajectory-tracking performance of the proposed controller in both longitudinal and lateral directions.

\begin{figure}[pos=h]
		\centering
		\includegraphics[scale=0.52]{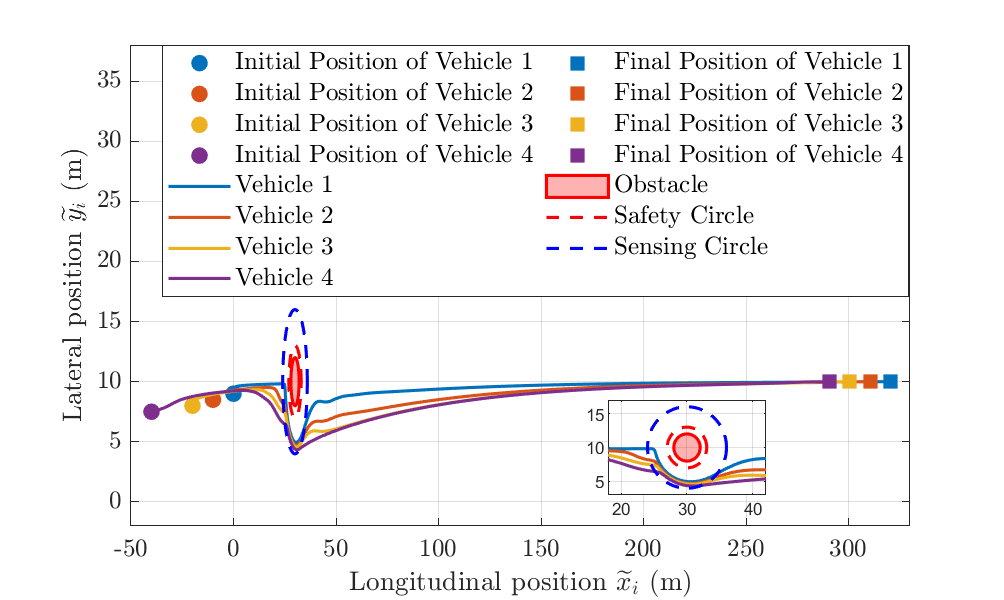}
		\caption{Platooning formation for networked vehicles with obstacle avoidance}
		\label{X-Y2}
	\end{figure}

    Fig.~\ref{X-Y2} shows the trajectories of all vehicles $[\widetilde{x}_i,~\widetilde{y}_i]^\top$, $(i=1,2,3,4)$. It can be observed that all vehicles follow the prescribed reference trajectory while maintaining the desired platoon formation. As the vehicles enter the obstacle sensing region, the APF generates a repulsive action that guides the platoon safely around the obstacle while preserving its formation. Once the obstacle is cleared, the repulsive action diminishes, allowing the vehicles to smoothly return toward the prescribed reference trajectory. These results demonstrate that the proposed controller simultaneously achieves trajectory tracking, platoon formation, and safe obstacle avoidance, thereby validating the theoretical results established in Theorem~1.

\begin{figure}
		\centering
		\hspace{-2cm}
		\begin{subfigure}{0.2\textwidth}
			\centering
			\includegraphics[scale=0.4]{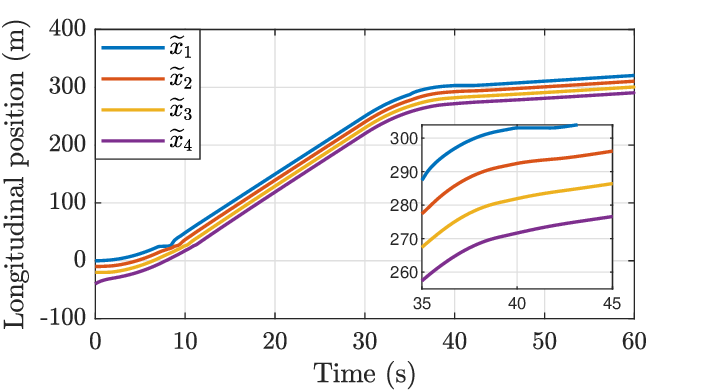}
			\caption{Longitudinal position}
			\label{X2}
		\end{subfigure}
		\hspace{0.7cm}
		\begin{subfigure}{0.15\textwidth}
			\centering
			\includegraphics[scale=0.4]{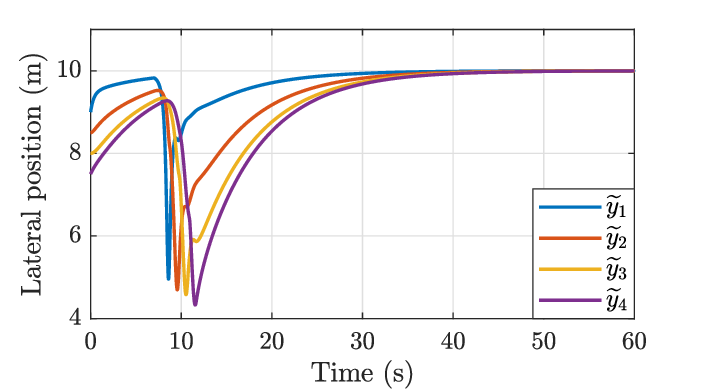}
			\caption{Lateral position}
			\label{Y2}
		\end{subfigure}
		\caption{Position trajectories of vehicles. (a) Longitudinal position, and (b) Lateral position}
		\label{position1}
	\end{figure}

\begin{figure}
		\centering
		\hspace{-2cm}
		\begin{subfigure}{0.2\textwidth}
			\centering
			\includegraphics[scale=0.4]{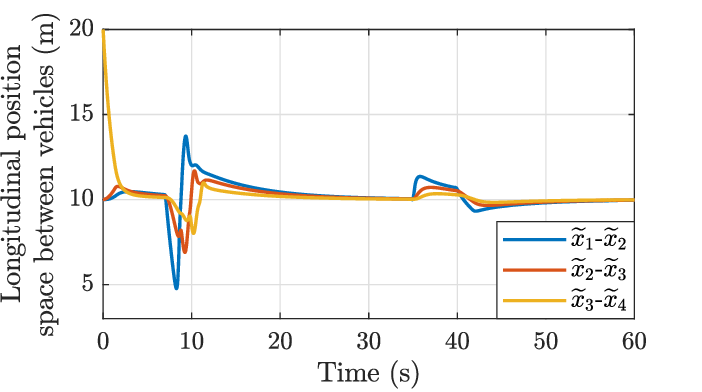}
			\caption{Longitudinal position}
			\label{X3}
		\end{subfigure}
		\hspace{0.7cm}
		\begin{subfigure}{0.15\textwidth}
			\centering
			\includegraphics[scale=0.4]{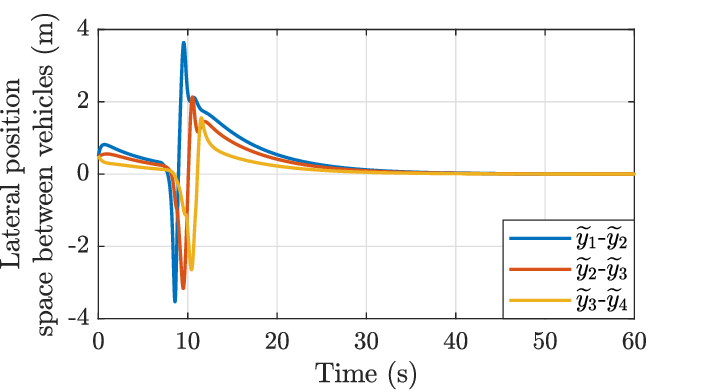}
			\caption{Lateral position}
			\label{Y3}
		\end{subfigure}
		\caption{Position space between vehicles. (a) Longitudinal position, and (b) Lateral position}
		\label{position2}
	\end{figure}

    Fig.~\ref{position1} presents the longitudinal and lateral positions of all vehicles along the desired trajectory,
    while Fig.~\ref{position2} shows the longitudinal and lateral spacing errors between adjacent vehicles. Although the desired spacing is a steady-state objective, the longitudinal spacing is roughly maintained even during the transients during obstacle avoidance and disturbance injection. The lateral spacing errors also exhibit temporary deviations, but remain bounded and converge to zero after the obstacle is bypassed and the disturbance is removed.
	\begin{figure}[pos=h]
		\centering
		\hspace{-2cm}
		\begin{subfigure}{0.2\textwidth}
			\centering
			\includegraphics[scale=0.4]{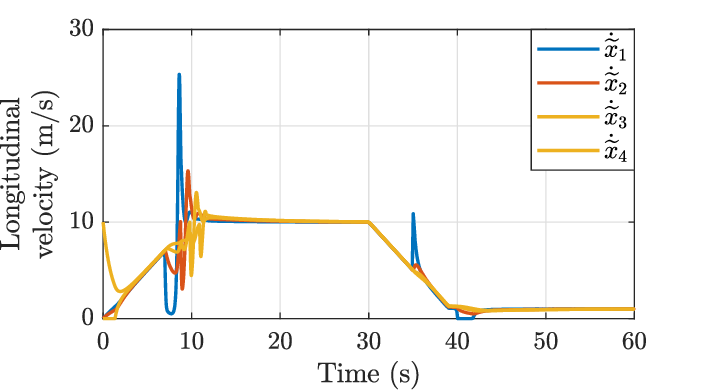}
			\caption{Longitudinal velocity}
			\label{X4}
		\end{subfigure}
		\hspace{0.7cm}
		\begin{subfigure}{0.15\textwidth}
			\centering
			\includegraphics[scale=0.4]{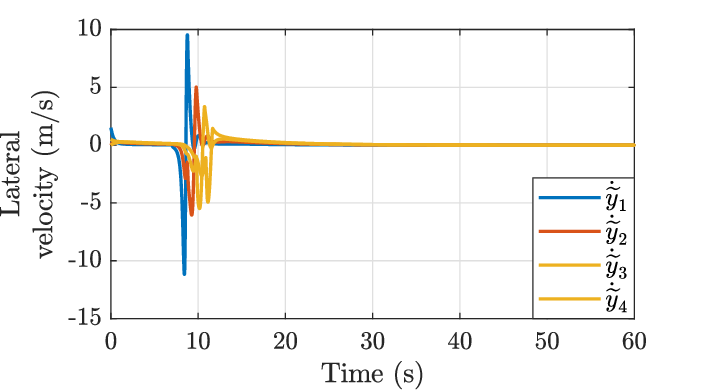}
			\caption{Lateral velocity}
			\label{Y4}
		\end{subfigure}
		\caption{Velocities of vehicles. (a) Longitudinal velocity, and (b) Lateral velocity}
		\label{speed2}
	\end{figure}
	\begin{figure}[pos=h]
		\centering
		\includegraphics[scale=0.5]{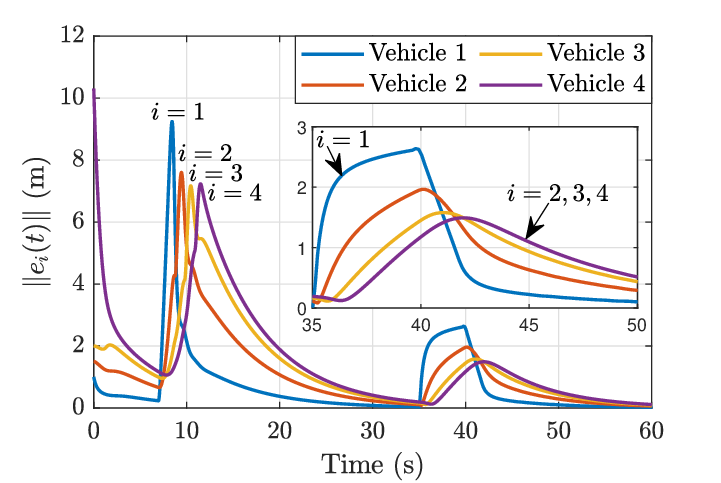}
		\caption{Euclidean norm of the position tracking error, $\|e_i(t)\|$, for individual vehicles}
		\label{fig:string_stability}
	\end{figure}

    The velocity responses in Fig.~\ref{speed2} show transient changes during obstacle avoidance and disturbance application, followed by recovery towards the reference velocities. This demonstrates velocity tracking and consensus in both longitudinal and lateral directions.

    Fig.~\ref{fig:string_stability} reports the individual tracking error norms.
    The result indicates that the tracking error does not amplify downstream along the vehicle string. After the transient effects subside, the error norms converge toward zero. These observations are consistent with the string stability notion established in Theorem~\ref{proposition_practical_isss} and Corollary~\ref{cor:inactive}.

    \section{Conclusion}
    This paper developed a distributed APF-based controller for vehicle platoons to address trajectory tracking, formation regulation, and velocity coordination in the presence of fixed obstacles and bounded disturbances. The OSNI property of the transformed vehicle dynamics was combined with the gradient structure of the attractive and repulsive potentials to construct a composite storage function. The resulting dissipation inequality established obstacle safety and forward completeness from safe initial configurations. To address scalability, a constructive spectral certificate was derived for periodic reference pinning, providing a lower bound on the smallest eigenvalue of the augmented Laplacian independent of platoon length. Under an additional uniform bound on the aggregate repulsive input, this certificate yielded practical input-to-state string stability. When repulsion remains inactive, the estimate reduces to standard input-to-state string stability, with exponential formation-error convergence in the disturbance-free case. The numerical example illustrated obstacle avoidance, disturbance rejection, and formation recovery. Future work will focus on certifying operating regions that ensure the required uniform repulsion bound, incorporating communication constraints, and experimentally validating the controller on mobile-robot platoons.
    
\printcredits

\bibliographystyle{cas-model2-names}

\bibliography{cas-refs}



\end{document}